\documentclass[10pt]{iopjournal}

\newcommand{\GRA}{{Gd$_3$Ru$_4$Al$_{12}$}}

\usepackage[sort&compress,square,numbers]{natbib}
\usepackage{graphicx}
\usepackage{amsmath}

\usepackage[T1]{fontenc}
\usepackage[utf8]{inputenc}


\DeclareUnicodeCharacter{2062}{}

\usepackage{url}

\begin{document}

\title{Magnetostriction of Gd$_3$Ru$_4$Al$_{12}$: indication of skyrmion phases by lattice effects}

\author{Justus Grumbach$^1$, Amol Deshmukh$^1$, Max Hirschberger$^{2,3}$, Rinsuke Yamada$^2$, Mathias Doerr$^1$, and Martin Rotter$^4$}

\affil{$^1$~Institute of Solid State and Materials Physics, TU Dresden, D-01062 Dresden, Germany.}
\affil{$^2$~Department of Applied Physics, The University of Tokyo, Bunkyo, Tokyo 113-8656, Japan.}
\affil{$^3$~RIKEN Center for Emergent Matter Science (CEMS), Wako, Saitama 351-0198, Japan.}
\affil{$^4$~$McPhase$ project, Sestiere Cannaregio 2904, 30121 Venezia, Italy.}
\email{justus.grumbach@tu-dresden.de}

\keywords{Magnetostriction, Skyrmion Lattice, Exchange interaction}

\date{\today}

\begin{abstract}
The hexagonal intermetallic \GRA{}, with a distorted ('breathing') kagome sublattice of magnetic Gd$^{3+}$ ions, has been reported to host skyrmion spin vortices of diameter $2\sim 3\,$nanometers. 
We investigated the coupling of crystal lattice and magnetic properties, with a focus on the skyrmion lattice (SkL) phase. For this purpose, we measured the anisotropic thermal expansion and magnetostriction of a single crystal by capacitive dilatometry. Lattice anomalies were identified in longitudinal and transverse striction data, to verify the magnetic phase diagram for $\boldsymbol H$ along all three principal crystallographic directions. In addition to the helical phase at zero field, we identified clear indications for the phase, associated with the SkL by earlier studies, at magnetic fields of $0.9-2.1\,$T applied along the $c$-direction. This phase is characterized by plateaus in the magnetostriction curves along all directions and an unexpected volume expansion. These magnetoelastic features may represent a new perspective on SkL phases with nanometric spin vortices.

To understand the microscopic basis of such topological skyrmion textures, the behaviour was analyzed by a mean-field simulation. The calculations demonstrate the importance of further-neighbour couplings, characteristic for the Ruderman-Kittel-Kasuya-Yosida (RKKY) interaction in metals. 
The classical dipole-dipole interaction as the sole anisotropic contribution and the influence of the third nearest neighbour are sufficient to stabilize both helical and SkL structures in \GRA{} within the present exchange model. A major characteristic of the skyrmion lattice in this material is a change in propagation vector, which is reflected also in the model calculation.
\end{abstract}

\vspace{2pc}

\vspace{2pc}

%
%
%

\section{Introduction}

In recent years, much physical investigation, both theoretical and experimental, has focused on topologically stable, unconventional magnetic structures such as vortices or skyrmion phases (for reviews see~\cite{back_2020, tokura2021}). To advance these studies, knowledge about the complex geometry and specific material parameters to stabilize these SkLs (= skyrmion lattices) is required. The potential of SkLs for new quantum technologies motivates comprehensive investigations, as skyrmions combine small size with stable information transfer for data storage in spintronic devices (\textit{e.g.} Ref.~\cite{kang2016}).   Centrosymmetric materials are increasingly discussed as SkL hosts~\cite{ishiwata_2011,ishiwata_2020,kolincio_2023}. The twisting mechanism for these topological quasiparticles is given by frustrated magnetism with competing interactions. Representative centrosymmetric skyrmion hosts, apart from Gd$_3$Ru$_4$Al$_{12}$, are Gd$_2$PdSi$_3$~\cite{Kurumaji_2019, Spachmann_2021, Paddison_2022} and GdRu$_2$Si$_2$~\cite{Wood_23, Paddison2024, Gries_2025, sourd_2026}, which highlights the important role of Gd$^{3+}$ ions. Another question is whether these skyrmion-candidates exhibit a single-\textbf{\textit{q}} or multi-\textbf{\textit{q}} ground state~\cite{gomilsek_2025}.

\begin{figure}[t]
\centering
  \includegraphics[width=1.\linewidth]{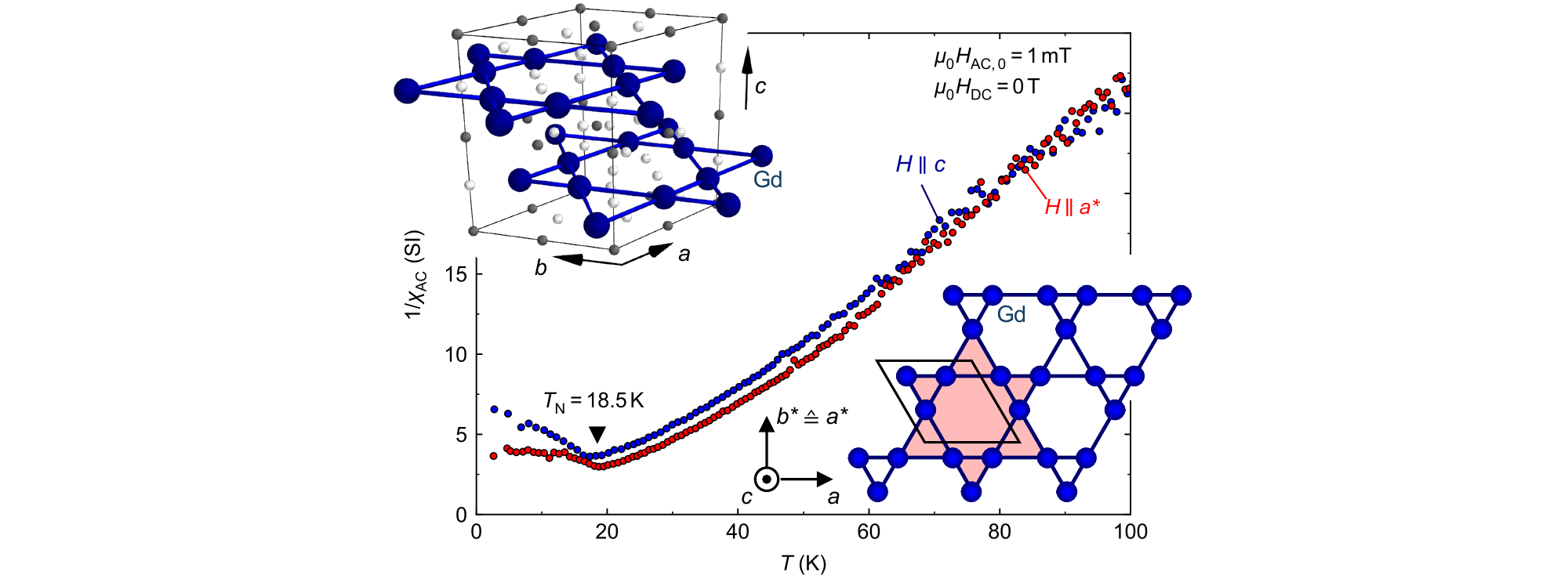}
  \caption{AC-susceptibility of Gd$_3$Ru$_4$Al$_{12}$ single crystals with field parallel ($\boldsymbol{H}\parallel a^*$) and perpendicular ($\boldsymbol{H}\parallel c$) to the pseudo-hexagonal plane. Insets: Upper left, the crystal structure of \GRA{} in the hexagonal $P6_3/mmc$ space group with Gd, Ru, Al atoms depicted in blue, dark grey, and white, respectively. The kagome pattern of the rare earth sublattice is emphasized by blue lines. Lower right, a single layer of the Gd sublattice in the $ab$ basal plane, with distorted (breathing) kagome network of magnetic ions. The red highlight emphasizes the kagome structure. The black rhombus indicates the crystallographic unit cell. 
  }
 \label{fig:acsusceptibility}
\end{figure}

Gd$_3$Ru$_4$Al$_{12}$ crystallizes in a hexagonal structure of the $R_3$Ru$_4$Al$_{12}$ ($R$=rare earth) type with the space-group $P$6$_3/mmc$, wherein magnetic Gd$_3$Al$_4$ layers and nonmagnetic Ru$_4$Al$_8$ layers are stacked alternately along the $c$ axis~\cite{nakamura_2018}. The Gd$^{3+}$ ions form a highly-frustrated breathing kagome lattice (see Fig.~\ref{fig:acsusceptibility}). Frustration is already given by the first nearest neighbours arranged in the small triangles. The crystallographic and magnetic properties were extensively examined~\cite{gladyshevskii_1993, ishiwata_2011,ishiwata_2020,chandragiri2016} (an overview about the complete $R_3$Ru$_4$Al$_{12}$ series is also reviewed in~\cite{ogunbunmi_2023,ge2012,henriques2016,upadhyay2017}). At temperatures of about 60~K the ferromagnetic coupling between the Gd$^{3+}$ ions forms trimers in the nearest-neighbour triangles, theoretically modeled by a combination of bilinear and quadrupolar exchange~\cite{nakamura_25}. With decreasing temperature, the magnetic RKKY interaction combined with an increased anisotropic component leads to a long-range antiferromagnetic order of Gd$_3$Ru$_4$Al$_{12}$ at $T_{\mathrm N}$~=~18.5~K, followed by another transition at $T$$_1$~=~17.0~K into the helical ground state of single-\textbf{\textit{q}} character~\cite{matsumura_2019}. Magnetism shows a rather small anisotropy in the basal $aa^*$ plane, but a notable anisotropy up to complete saturation at $\mu_0H_{sat}$~$\sim$~4.5~T~\cite{nakamura_2023} along the $c$-direction. The SkL develops between $1.2\,$T and $2.1\,$T for magnetic fields in $c$-direction~\cite{hirschberger_2024}. The authors of~\cite{hirschberger_2021} demonstrate a fragile balance between helical, SkL, and transverse conical (cycloidal) order. It could be demonstrated by a model calculation that a combination of RKKY and anisotropic dipolar interactions and thermal fluctuations gives rise to the stabilization of a SkL in a centrosymmetric material~\cite{wang2020,bouaziz2022,mo2025}; other theoretical works shed light on further aspects~\cite{okubo2012,hayami2025}. Additionally, the SkL exhibits a commensurate locking to the underlying crystallographic lattice, $i.e.$ strong magnetoelastic coupling is therefore expected~\cite{hirschberger_2024}.

Furthermore, former magnetoelastic measurements on skyrmion candidates (\textit{e.g.} MnSc$_2$S$_4$~\cite{grumbach2025}) showed a sharp response from the skyrmionic state. The similarity of these materials concerns (a) a negligible single-ion anisotropy, (b) centrosymmetric skyrmions, and (c) a single-\textit{\textbf{q}} ground state, raising the question of whether the SkL in Gd$_3$Ru$_4$Al$_{12}$ also exhibits a notable magnetoelastic response.
This would open up the possibility that the behaviour of the crystal lattice based on magnetoelastic interactions could indicate the formation and stability of SkL structures (compare~\cite{nii2015,mo2025}). A first hint from other results (REXS) that the skyrmions seemingly couple onto the lattice is the transition of propagation-vector components from $q=0.27$ in the ground state to commensurate $q=0.25$ in the SkL.

Performing high-resolution dilatometry in this present work, we demonstrate the influence of strong magnetoelastic coupling in Gd$_3$Ru$_4$Al$_{12}$ and show whether lattice distortions or symmetries can favour or prevent the formation of the SkL phase. The measurement of all components of the striction tensor (see eq.~\ref{matrix}) also allows us to track volume effects and anisotropy in the lattice, completely. A comparison of the skyrmionic features in experiment and theory is a main part of this work.

\section{Experimental}
High quality single crystals of Gd$_3$Ru$_4$Al$_{12}$ were grown by the high-vacuum floating zone method as described in Ref.~\cite{hirschberger_2019}. We used single crystals from the same badge as used for former investigations of REXS or transport, where the existence of the SkL was shown.
The single crystals were examined for grain boundaries and impurity phases under a polarization optical microscope and further characterized by Laue X-ray diffraction. Their single-phase nature was confirmed by powder X-ray diffraction on pulverized single crystals.  Samples were cut into the shape of mm-sized cubes, suitable for our dilatometry method. As a further basic characterization, ac-susceptibility was used to confirm the magnetic properties of the crystal later used for dilatometry. All measurements were performed on the same specimen.

The magnetoelastic investigations were carried out using a miniaturized high-resolution capacitive dilatometer~\cite{rotter_1998} mounted in an Oxford Instruments $^4$He flow cryostat. The cube-like shape of the crystal allows us to measure all strain components dependent on temperature (thermal expansion~=~TE) or magnetic field (magnetostriction~=~MS), over the temperature range $1.5-300\,$K and at fields up to $10\,$T. The sweep rate of the superconducting magnet was between $0.05\,$T/min and $0.25\,$T/min, starting after zero-field cooling (ZFC). The resolution in relative length changes, ${\varepsilon_i}$=$\Delta L/L$, was about $10^{-8}$ when assuming thermal stability. The applied force to fix the sample in the dilatometer-cell can be estimated to be in the typical range of small hand-screw forces of below 10\,N, leading to an uniaxial stress of below 10\,MPa, orders of magnitude below the GPa-range of typical stress experiments. 

\section{Results and discussion}

\subsection{Magnetic susceptibility and anisotropic effects}
Figure~\ref{fig:acsusceptibility} shows the inverse ac susceptibility in zero field with magnetic fields applied parallel and perpendicular to the basal plane. The measurements were performed with an excitation frequency of 1\,kHz and amplitude of 10\,Oe. 
The slight differences suggest different strengths of the in-plane and out-of-plane exchange interactions, and a predominant in-plane orientation of the moments. The depicted \textit{in-phase} component of the susceptibility is highly sensitive to phase transitions and correlation effects. Starting from a linear trend at high temperatures, a distinct deviation becomes apparent below approximately $60\,$K, characteristic of coupling in the triangular kagome structure and the formation of trimers. The effective moment of $\mu_\mathrm{eff} = 21.3\,\mathrm{\mu_B}$, calculated by the Curie-Weiss approximation between the transition and 30\,K, agrees with the formation of these spin-trimers ($S = 21/2$) in the paramagnetic phase at low temperatures by the nearest neighbours \cite{matsumura_2019, nakamura_25}. Furthermore, the long-range antiferromagnetic order is clearly visible at $T_N=18.5\,$K. The differences of the curves below this temperature once again demonstrate the anisotropic nature of Gd$_3$Ru$_4$Al$_{12}$. 
All these results are in line with former temperature-dependent magnetization measurements \cite{nakamura_2023, hirschberger_2019}.

\begin{figure*}[t]
  \centering
  \includegraphics[width=0.6\linewidth]{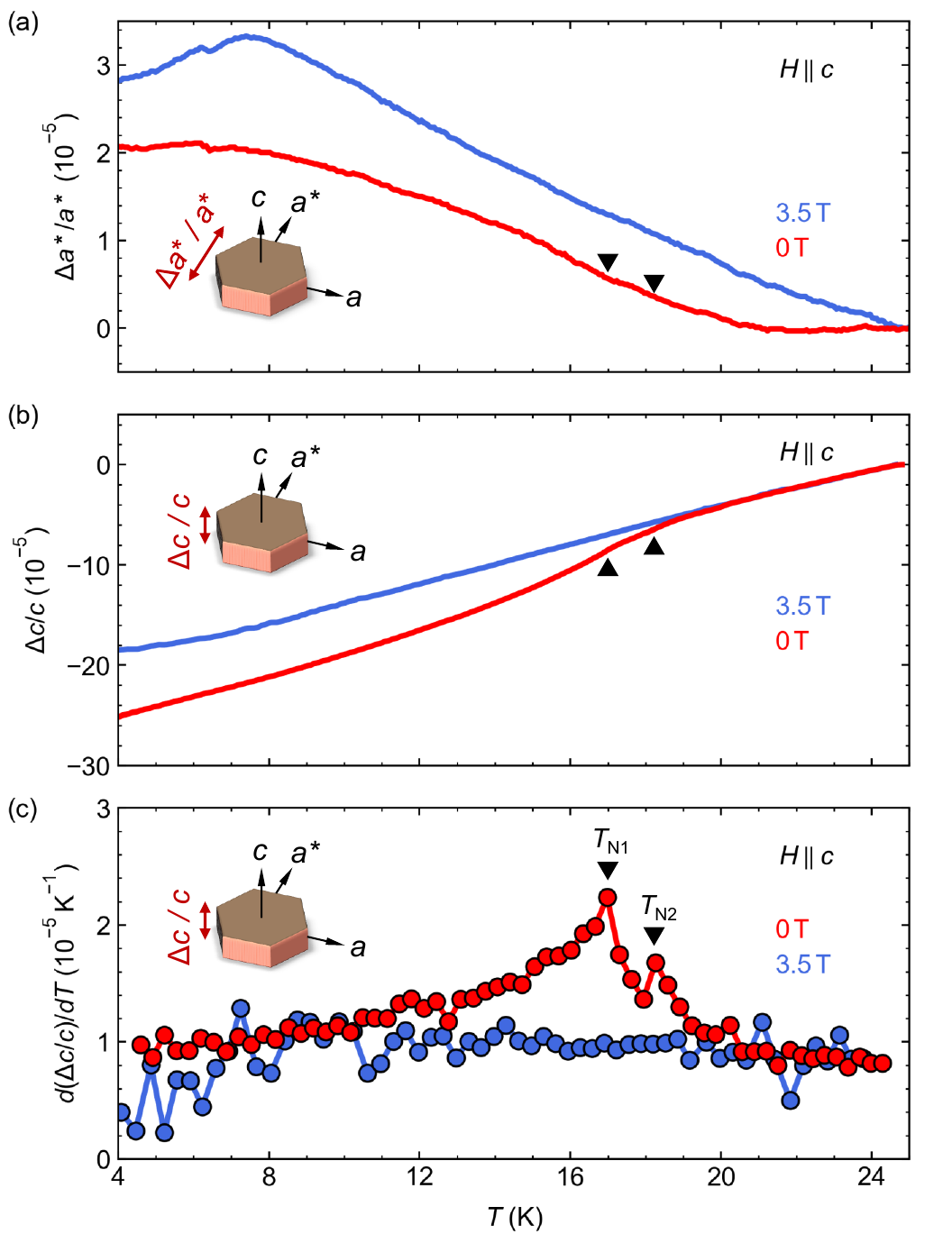}
  \caption{Thermal expansion at zero field and with a magnetic field of $3.5\,$T applied along the $c$-direction. (a) Expansion along the $a^*$-direction. (b) Expansion along the $c$-direction. The curves are selected from the complete data set shown in Fig.~\ref{fig:thermalexpansion} in the appendix. Panel (c) is the derivative of (b), termed $\alpha_c^c$ in our definition. All measurements were taken after zero field cooling (ZFC). The transition-temperatures $T_\mathrm{N1}$ and $T_\mathrm{N2}$ are indicated by black triangles.}
  \label{fig:te_c}  
\end{figure*}

\subsection{Thermal expansion and magnetostriction}
The anisotropic behaviour of Gd$_3$Ru$_4$Al$_{12}$, caused by the layered structure with a frustrated kagome lattice in the basal plane, is also reflected in the measured magnetoelastic properties.
We are able to record the main-diagonal elements of the strain tensor $\varepsilon^i = \varepsilon_{ii'}\delta_{ii'}$, written with $i=a, a^*, c$ as a column-vector. Each of these normal strains can be measured with the external field oriented along all three crystallographic directions. So the vector of the normal strains $\varepsilon^i$ develops into the dilatometry-matrix taking into account magnetic fields along the same directions $j=a, a^*, c$ 
\vspace{0.2cm}
\begin{equation}
\hspace{1.5cm}\varepsilon_{j}^{i}(\boldsymbol{H}, T) \equiv
\left(
\begin{array}{ccc}
\varepsilon_a^a & \varepsilon_{a}^{a*} & \varepsilon_a^c \\
\varepsilon_{a*}^{a} & \varepsilon_{a*}^{a*} & \varepsilon_{a*}^{c} \\
\varepsilon_c^a & \varepsilon_{c}^{a*} & \varepsilon_c^c
\end{array}
\right),
\label{matrix}
\end{equation}
\vspace{0.2cm}

where the upper index represents the strain and the lower the field direction. The measurement of all these nine strain/field configurations allows us to gain a sizable set of informations about the lattice effects.
Magnetic transitions in dilatometry are thermodynamically related to extrema of the striction coefficients ($\alpha_j^i(T)=\frac{\partial}{\partial T} (\varepsilon_j^i(T))$, $\lambda_j^i(\boldsymbol{H})=\frac{\partial}{\mu_0\partial\boldsymbol{H}}  (\varepsilon_j^i(\boldsymbol{H}))$, example shown in Fig.~\ref{fig:te_c}(c)) according to Ehrenfest's theory of phase transitions. However, for the sake of clarity, we will mostly discuss the raw measurement data below, the phase transitions are therefore represented as kinks and turning points. 

\subparagraph{}
The measurements with the field along the $c$-direction are of primary interest, as these are directly linked to the formation of skyrmions, and a more segmented phase diagram is expected. Therefore, we focus on this field direction in section~3.2 (A complete overview of all temperature-dependent measurements is presented in Fig.~\ref{fig:thermalexpansion} of the Appendix). Strictly speaking, fields applied in the plane lead to a distorted symmetry, and thus to an exclusion criterion for possible skyrmions.
The lattice effects depending on temperature (TE, see Fig.~\ref{fig:te_c}(a/b)) consist of the magnetic effect and the underlying phononic expansion due to anharmonic lattice vibrations. This induces strongly increasing curves of the strain in $c$-direction (b), opposite to less steep descending curves measuring along $a^*$ or $a$-direction (a). The zero-field measurements (red curves, see also Fig.~\ref{fig:te_c}(c)) exhibit magnetic transitions at about $16.5\,$K and $T_N=18.5\,$K. We compare it with the measurements, recorded at $3.5\,$T, showing a notable expansion effect up to $7\cdot 10^{-6}$ due to the external magnetic field. In this measurement, only one weaker transition is visible at about $7\,$K, notable in $a^*$-direction and in the expansion coefficient (Fig.~\ref{fig:te_c}(c)).

\begin{figure*}[t]
  \includegraphics[width=\textwidth]{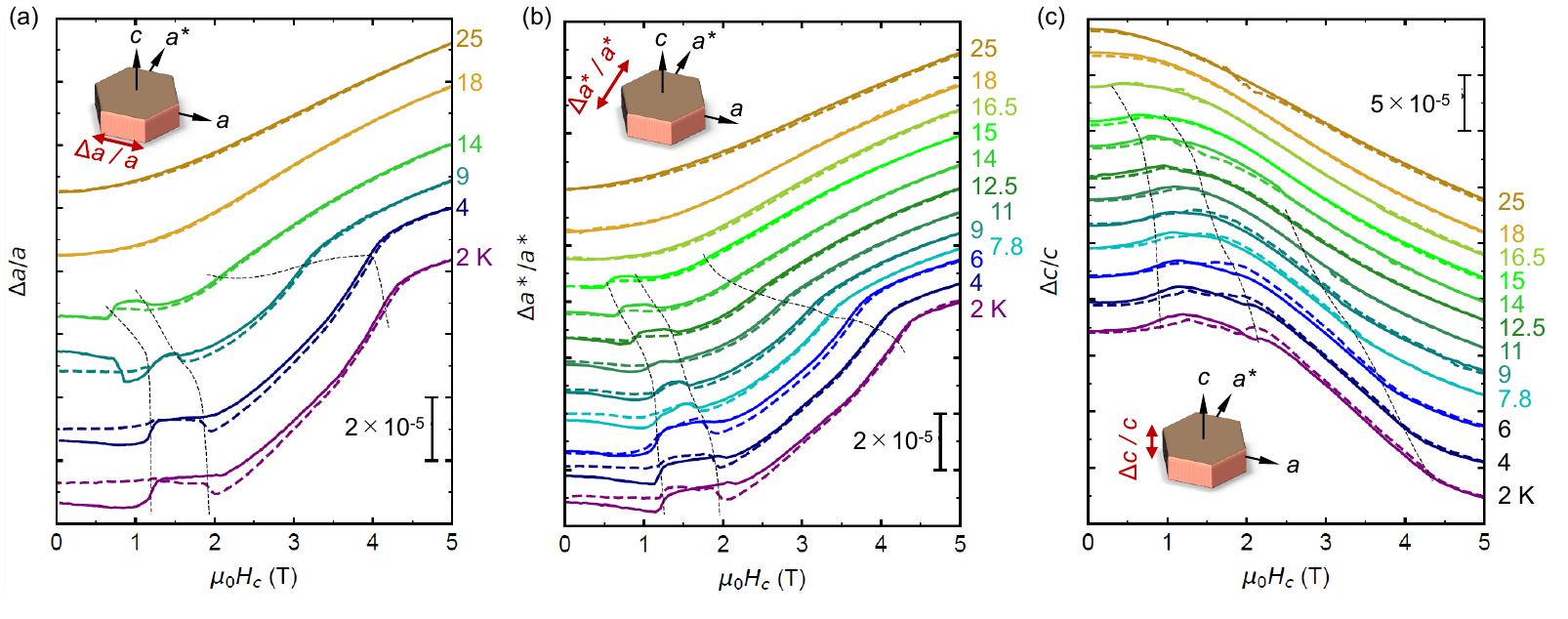}
  \caption{Magnetostriction data along the main crystallographic axes $a, a^*$, and $c$ at magnetic fields applied along the $c$-direction between $2$ and $25\,$K. 
  The arrangement of the panels reflects the third line of the dilatometry tensor; compare eq.~(\ref{matrix}). All measurements were taken after zero field cooling (ZFC) from the paramagnetic phase at $25\,$K. Solid lines indicate up-sweeps, whereas dashed lines represent down-sweeps. The curves are shifted for better visibility. Phase transitions are indicated by broken black lines.}
  \label{fig:ms_c}  
\end{figure*}

\subparagraph{}
To refine the transitions, especially concerning the SkL, we move on to the magnetostriction (MS) measurements at constant temperatures, presented in Fig.~\ref{fig:ms_c}. Generally, for fields in $c$-direction, strains along $a$ and $a^*$ rise, while the $c$-axis compresses towards larger magnetic fields. Below the Néel-temperature two transitions enclose a plateau-like area in a field range of about $0.9\,$T~-$2.1\,$T with a magnitude up to 10$^{-5}$, approximately, in all three crystallographic directions. The transitions enclosing the phase are both hysteretic with a steep jump when entering the phase compared to a less distinct anomaly when leaving the plateau. The phase observed in this way is expected to be triple-$\textit{\textbf{q}}$ (see \textit{e.g.} \cite{hirschberger_2019, nakamura_2018}) and exhibits a notable volume effect (compare Fig.~\ref{fig:konturlam} and discussion in section~3.4) by expanding in every direction compared to the neighbouring phases. This shows that the coupling of the skyrmions to the crystal lattice is a decisive effect.
The feature exists down to the lowest temperature of $2\,$K. Note in this regard that the extension down to the lowest temperature is a signature of centrosymmetric skyrmion phases. Towards higher temperatures, the plateaus disappear at about $15\,$K. 

\subsection{$H-T$ phase diagrams}
\begin{figure*}[t]
  \includegraphics[width=\textwidth]{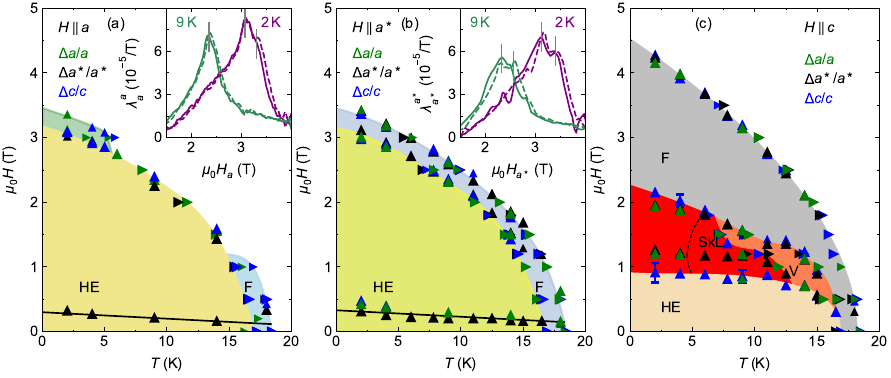}
  \caption{Magnetic phase diagrams of Gd$_3$Ru$_4$Al$_{12}$ for magnetic fields applied along the three high-symmetry directions of the hexagonal crystal lattice. The phase transitions detected by thermal expansion are indicated by triangles pointing to the right, whereas transitions taken from magnetostriction are indicated by triangles pointing to the top. The colours of the symbols indicate the direction of strain, based on which each of these transitions was recorded. The inset of panels (a) and (b) shows the magnetostrictive coefficient $\lambda_a^a$, respectively $\lambda_{a^*}^{a^*}$ at $2\,$K and $9\,$K, full lines indicate up-sweeps, dashed lines down-sweeps. In panel (c) The three blue errorbars mark the uncertainities of the transitions in $c$-direction. The dotted line indicates the transition between TC and SkL, as observed earlier \cite{hirschberger_2019}.}
\label{fig:phasediagram}
\end{figure*}

Based on the analysis of the TE and MS curves, especially by using the minima/maxima of the derivatives with respect to temperature or magnetic field (see insets of Fig.~\ref{fig:phasediagram}) we are able to construct phase diagrams for all field directions.

The ground state is expected to be a single-\textit{\textbf{q}} equal moment helix (HE). Almost horizontal lines with nearly no temperature dependence occur already at about $0.3\,$T in the phase diagrams with magnetic fields in the \underline{basal plane} (Fig.~\ref{fig:phasediagram}(a,b)). They can be assigned to the domain character of the zero-field phase. 
Since all propagation vectors lie along crystallographically equivalent $a^*$ directions, the domain selection in $\boldsymbol H\parallel a^*$ leads to a single domain state, whereas for $\boldsymbol H\parallel a$ two domains are equally favourable.
The selected HE phase describes a major area, up to about $3\,$T at lowest temperatures. With increasing field in the basal plane, the moments originally aligned in a hexagonal arrangement are increasingly turned into the direction of the field, creating an antiferromagnetic alignment of moments in the selected helix variant. In zero field, the narrow F phase forms shortly before the emerging paramagnetic state. A decisive difference between both field-directions $a$ and $a^*$ occurs concerning this intermediate phase F. Above about 1.2~T it vanishes for $\boldsymbol H\parallel a$, whereas this slim amplitude modulated phase could be followed down to zero temperature for $\boldsymbol H\parallel a^*$. 
A microscopic explanation is offered by~\cite{nakamura_2023}, where the phase F is described as a consequence of the coexistence of out-of-plane and in-plane anisotropy and is therefore fan-like. Following this model, $c$-axis anisotropy is suppressed for magnetic fields in $a$-direction, leading to the difference between both phase diagrams.
This difference is illustrated by the behaviour of the magnetostriction coefficients in the inset of Fig.~\ref{fig:phasediagram}(a,b). In $a^*$-direction we see two clearly separated peaks, whereas for fields in $a$-direction one major peak dominates. A smaller peak appears at higher fields, in measurements below 6\,K, opening a possible new magnetic phase. This would not be connected to the F-phase, as emphasized by the curves in intermediate temperatures (\textit{e.g.} 9\,K).

Compared to the phase diagrams for fields along the $a$- or $a^*$-direction, the situation is quite different for the \underline{$c$-direction} (see Fig.~\ref{fig:phasediagram}(c)). In zero field, the stabilized phases are the same. Again, there is the narrow intermediate phase F between $T$~=~16.5~K and $T_N$~=~18.5~K and the helical ground state below 16.5~K. Different from the other phase diagram, the phase F is not only a small stripe with increasing field, but it widens. This is in line with the explanation for F by the coexistence of in-plane and out-of-plane anisotropy, since magnetic fields along the hard $c$-axis favour fan-like structures. For the HE ground state, we find no domain selection, because we apply the magnetic field perpendicular to all possible propagations. Different from the basal plane directions, a separate region is located between the helical phase and the fan-like phase, formerly reported to host triple-\textit{\textbf{q}} magnetism. 
The magnetic couplings out-of plane are weaker compared to first neighbor in-plane coupling. Hence, the transition in this intermediate phase is recorded by measurements along $c$-direction by a less pronounced yet similar anomaly compared to in-plane investigations. Exemplary error bars are added to the affected points. 
Our data also suggests one further transition in this area. Corresponding to former findings, the phase at higher temperatures can be identified as the previously investigated triple-\textit{\textbf{q}} phase~V, which is a candidate to be an incommensurate skyrmion-phase \cite{hirschberger_2024}. Being less sensitive to misalignments, phase~V shows its clear difference compared with the other phase, despite being triple-\textit{\textbf{q}}, as well. As suggested by our data, the phase boundary of phase~V terminates at a finite field above approximately 0.5~T and does not extend to zero field. This rules out the existence of a critical point. 
In the region at lower temperatures we cannot distinguish formerly reported SkL and tilted conical (TC) phases~\cite{hirschberger_2019}, not even if the same field histories were performed. For this reason we introduce the SkL-phase in the phase diagram separated to the TC-phase by a broken line, taken from \cite{hirschberger_2019}. 
The sequence “paramagnetism - fan phase - SkL” at a constant temperature is comparable to the procedure of a stepwise formation of the highly symmetrical skyrmion structure or, as explained in detail in~\cite{mito_2024}, to a condensation process gas - liquid - solid. This appears to be a specific feature of centrosymmetric compounds.  Finally, the saturation field $4.5\,$T is a bit higher than that of $3.5\,$T in the plane, which once more marks the $c$-direction as the magnetically hard axis.

To summarize, the magnetic phases of Gd$_3$Ru$_4$Al$_{12}$ are well reflected in dilatometric measurements due to the magnetoelastic coupling and the ($H-T$) phase diagram could be confirmed. 

\subsection{Positive volume effect of the SkL phase}

It is clear from the dilatometric data that the SkL phase in Gd$_3$Ru$_4$Al$_{12}$ (as in the majority of other cases) is linked to a critical field in $c$-direction, in this case $\mu_0 H_c=0.9\,$T. Such a minimum field is a prerequisite for a SkL phase characterized by symmetric triple-\textbf{\textit{q}} propagation (compare~\cite{mito_2024}). For the lattice, we observe a plateau in the strain along all three crystallographic directions. This corresponds to an expanded volume in this region. We present this volume effect calculated by

\begin{eqnarray}
\Delta V/V_c = \varepsilon_c^a + \varepsilon_c^{a^*} + \varepsilon_c^c
\label{dVVcalc}  
\end{eqnarray}

\begin{figure*}[t]
\centering
\includegraphics[width=1.\textwidth]{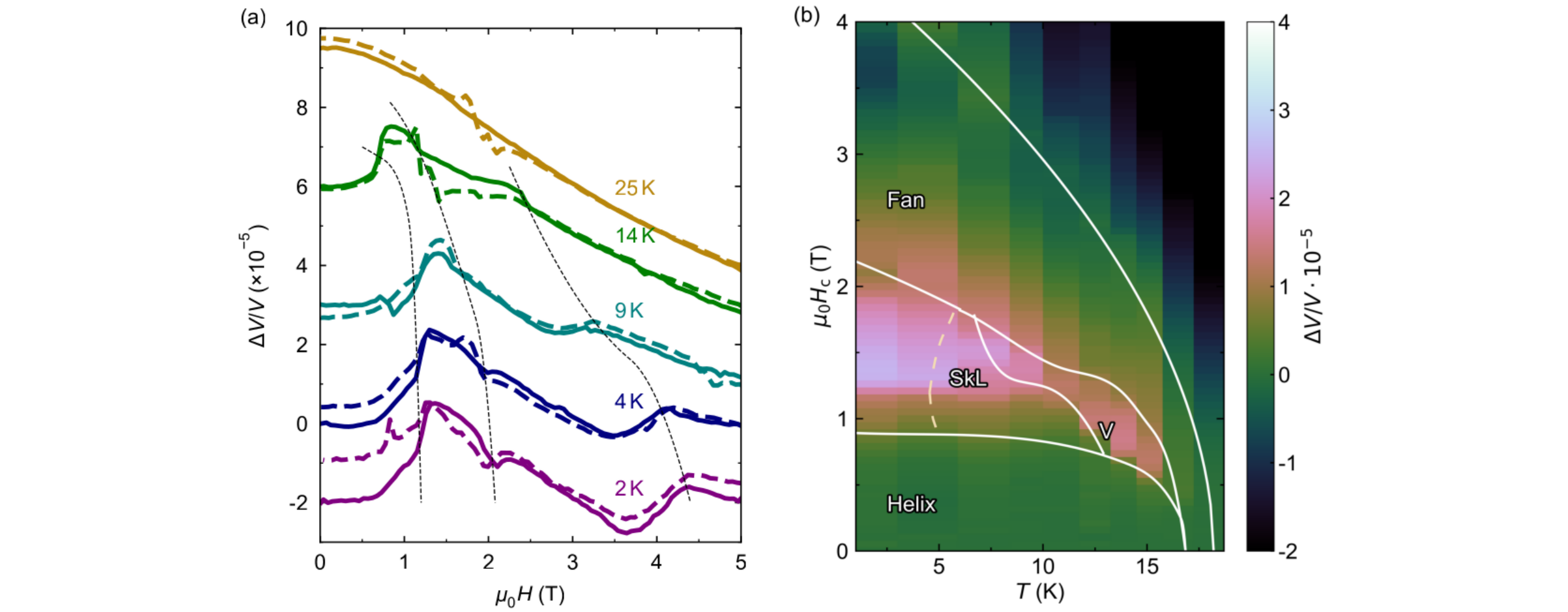}
\caption{(a) Relative change in unit cell as a function of magnetic field applied along the $c$-direction, at selected constant temperatures. Full lines and dashed lines indicate up-sweeps and down-sweeps, respectively. The former are used in (b) to present a $(H-T)$ contour plot of the volume change, with the volume in the zero-field cooled state at $0\,$T set to zero at each temperature. The broken line indicates the transition between TC and SkL, as observed earlier \cite{hirschberger_2019}.}
\label{fig:konturlam}
\end{figure*}

in Fig.~\ref{fig:konturlam}(a). 
We interpolated the three data sets (similar amount of measured points) based on the measurements along the $a$-direction for Fig.~\ref{fig:konturlam}(a-b).
Indeed, we find a expanded volume associatable with the triple-\textbf{\textit{q}} state, which interrupts a generally negative sloped behaviour.
Alignment errors can be excluded to be responsible for this effect. A tilt of only 5$^o$ away from the $c$-axis would lead to a major restriction of the intermediate phase, whereas it completely disappeares at about 10$^o$ \cite{hirschberger_2021}. A misalignment in-plane is also not likely, because of the differences and anisotropies in our in-plane results (see Figs. \ref{fig:phasediagram}, \ref{fig:magnetostriction}, and \ref{fig:thermalexpansion}).
Indeed, a change of the elastic constants due to the change of propagation vector components \textit{q} from $0.27$ to $0.25$ \cite{hirschberger_2024, matsumura_2019} could be an explanation for the volume effect. The influence of transversal stresses will be discussed in the supplement.
For an intuitive picture regarding the reduced propagation vector, the thereby slightly decreased canting angle between neighbouring moments in-plane favours larger distances between them for ferromagnetic nearest neighbour exchange. Therefore, in comparison with other magnetic structures, the SkL phase is highlighted by an expanded lattice volume in Gd$_3$Ru$_4$Al$_{12}$. We emphasized the effect also with the contour plot (Fig.~\ref{fig:konturlam}(b)), which was rendered based on the MS data with increasing field. We subtracted the value at 0\,T in all data sets to eliminate phononic effects and reveal the pure magnetic expansion effect. 
Similarly sharp transitions of skyrmion phases in magnetostriction were also found in the case of Gd$_2$PdSi$_3$~\cite{Spachmann_2021} and GdRu$_2$Si$_2$~\cite{Gries_2025}, where it appears as a step-like anomaly. The discussed volume effect is compound-specific. Despite, an unusual plateau state also appears in studies of MnSc$_2$S$_4$~\cite{grumbach2025}. In general, pronounced volume effects can suggest the presence of unconventional magnetic structures.

\section{Theoretical considerations and simulation}

In addition to the experimental investigations, we used the mean-field
simulation program \textsc{McPhase} \cite{mcphasemanual} to rationalize the overall magnetic behaviour for the different orientations as well as the magnetoelastic
response to skyrmions. We set up a model taking into account only effects of
exchange striction, since the crystal field splitting for the Gd$^{3+}$ ions is smaller than the dipolar contribution. Therefore, to account for the most significant contributions, no crystal field will be included in our model, which is a reasonable praxis for Gd$^{3+}$-based compounds \cite{Rotter2003}. The basic Hamiltonian then appears as
\begin{eqnarray}
\hspace{1.3cm}\mathcal{H}
&=& \mathcal{H}_0 + \mathcal{H}_Z + E_{el} \nonumber\\
&=& -\frac{1}{2}\sum_{ij,\alpha\beta}\mathcal{J}_{\alpha\beta}(\boldsymbol{R}_{ij})S_{\alpha}^i S_{\beta}^j  - g_s\mu_B\sum_i \boldsymbol{H}\!\cdot\!\boldsymbol{S}^i + \frac{V}{2}\sum_{\alpha\alpha'\beta\beta'} c^{\alpha\alpha'\beta\beta'}\,
   \varepsilon_{\alpha\alpha'} \varepsilon_{\beta\beta'} ,
\label{Hsum}  
\end{eqnarray}

where the first term denotes the full RKKY magnetic exchange, including anisotropic dipole interactions CD,

\begin{eqnarray}\label{Jsum}
\hspace{1cm}{\mathcal J}_{\alpha\beta}(\boldsymbol R_{ij})=\delta_{\alpha\beta} {\mathcal J}^{\rm RKKY}(\boldsymbol R_{ij})+{\mathcal J}^{\rm CD}_{\alpha\beta}(\boldsymbol R).
\end{eqnarray}

The second term is the Zeeman effect, and the latter describes the elastic energy. $\boldsymbol{H}$ is the external magnetic field, $\boldsymbol{S}^i$ is the spin of ion $i$ in units of $\hbar$, $g_s$ is the spin Landé-factor, and $\boldsymbol{R}_{ij}$ is the connection vector between ions $i$ and $j$.
The magnetoelastic properties can be simulated by linear expansion of the strain dependence of the RKKY-interaction. Minimising the free energy with respect to the strain $\varepsilon_\alpha$ by setting zero the derivatives with respect to $\varepsilon_\alpha$ leads to the expression for the magnetoelastic stress
\begin{eqnarray}
\sigma_\alpha = \sum_{\beta=1}^6  c^{\alpha\beta} \varepsilon_{\beta}
= \frac{1}{2}\sum_{ij}\frac{\partial {\mathcal J}^{\rm RKKY}(\boldsymbol R_{ij})}{\partial \varepsilon_{\alpha}}\langle \boldsymbol{S}^i\cdot\boldsymbol{S}^j\rangle.
\end{eqnarray}

To perform such a calculation, we have to develop models for the exchange and the elastic constants tensor. Both are described in detail in the supplement alongside an expansion of the exchange derivative. The RKKY exchange could be modelled best based on exchange-values according to \cite{hirschberger_2019} with factor $A$~=~130~meV and Fermi wave-vectors $k_{x}$~=~$k_{y}$~=~1.25~\AA$^{-1}$, and $k_{z}$~=~1.555~\AA$^{-1}$, applied up to the sixth neighbour. The hexagonal symmetry is the reason for this particular Fermi wave-vector anisotropy. The model describes the system as a case of anisotropic Fermi surface, RKKY exchange, and negligible elastic anisotropy.

\begin{figure*}
  \includegraphics[width=\textwidth]{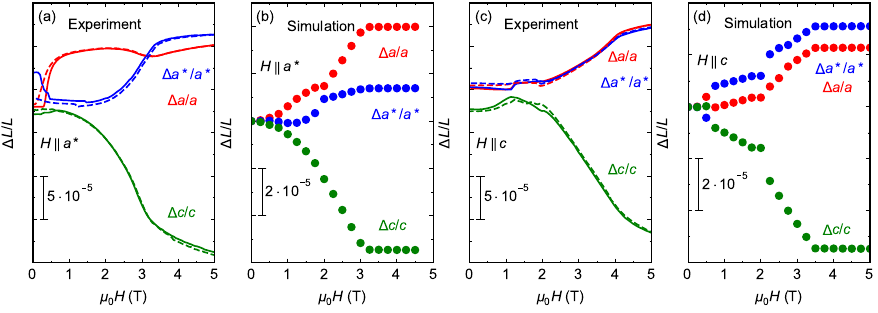}
  \caption{Direct comparison of magnetostriction experiments along all three crystallographic directions at $4\,$K with simulations. Experiment (a) and simulation (b) for magnetic field oriented along $a^*$ as well as experiment (c) and simulation (d) for magnetic field oriented along $c$.}  \label{fig:sim}
\end{figure*}

Selected results of the simulation are shown in Fig.~\ref{fig:sim}. Panels (a) and (b) show the expansions in all directions with magnetic fields along the $a^*$-direction at 4~K, whereas (c) and (d) show the same for magnetic fields along the $c$-direction.  General aspects which match for both field-orientations are the positive expansions in-plane accompanied by a out-of-plane compression. Also the saturation fields and the order of magnitude of the effects match approximately. The ground state, also calculated by \textsc{McPhase}, is single-$\textit{\textbf{q}}$. For $\boldsymbol H\parallel a^*$, the simulation resembles the anisotropic behaviour in-plane, where the $a$-direction already expands decisively below 1~T. 
In the model calculation this expression occurs at a somewhat higher field of 1-2~T.
We can show that our model which only takes the most relevant interactions into account is capable of major experimental results. Anyway, for $\boldsymbol H \parallel c$ we see a difference between experiment and theory. In our simulation appears a stepped region between approximately 0.75~T and 2~T in all three directions. We find a commensurate triple-$\textit{\textbf{q}}$ structure, as expected in this region. Note that this effect is similar to the appearence of skyrmion phases in magnetostrictions of related Gd$_2$PdSi$_3$ \cite{Spachmann_2021} or GdRu$_2$Si$_2$ \cite{Gries_2025}. However here, all our experiments show a positive lattice volume effect in this field range, which breaks the volume-conservation of the exchange-striction model in nearly isotropic elasticity. This discrepancy can be explained by our use of fixed elastic constants during the simulation. It is possible that these parameters change when entering the SkL phase in this special compound, because of changed propagation components or additional effects due to increased inter-layer couplings. Indeed, strong effects in ultrasound-experiments on other skyrmion-compounds support this statement \cite{grumbach2025, sourd_2026}.

Another decisive result of our simulation was based on the number of neighbours considered for our exchange model. Reducing from the originally used six neighbours we could point out the crucial role of the third nearest neighbour, which is the first nearest neighbour out-of-plane. Taking this neighbour into account stabilizes the triple-$\textit{\textbf{q}}$ phase and the ground state. This points towards its decisive role in stabilizing this special structure in an intermediate field region within the present model, which corresponds to former findings \cite{hirschberger_2021, mo2025}.

Additionally, we also simulated that the components of the \textbf{\textit{q}}-vectors are reduced from $0.27$ in neighbouring states HE and F to $0.25$ in the triple-$\textit{\textbf{q}}$ state. This is also claimed experimentally \cite{hirschberger_2024} via high-resolution resonant elastic X-ray scattering (REXS) and can be described as a docking of the propagation vector onto the lattice. 

\section{Conclusions}
In summary, we were able to perform a comprehensive dilatometric investigation of Gd$_3$Ru$_4$Al$_{12}$ with studies of all three crystallographic directions. This leads to a broad magnetostrictive picture, allowing us to understand the spin-lattice interplay of this compound and shed light on volume effects.

The experimental facts demonstrate that a strong connection of the crystallographic lattice and the magnetic structure exists in Gd$_3$Ru$_4$Al$_{12}$, which affects the formation of a stable SkL phase, identified by further studies. It has been shown that the magnetic propagation vector changes to a commensurate value, locked to the crystal lattice, when entering the triple-$\textit{\textbf{q}}$ state. This coupling between lattice and the commensurate phase induces magnetostrictive effects with a non-zero volume effect.

We also carefully studied the zero-field ground state of \GRA{}. As discussed in~\cite{matsumura_2019}, a ground state with single-\textbf{\textit{q}} structure of trimerized Gd$^{3+}$ triangles can be assumed.
Further, the magnetostriction is irreversible in small fields in-plane, which is caused by domain selection, which is also in line with the single-\textbf{\textit{q}} ground state.

In addition, major magnetostriction results are well understood by a mean-field simulation. The general trends of the experimentally recorded data sets agree well with the simulations. A refined analysis of the free energy contribution of the propagations indeed confirms the presence of both intriguing phases, single-\textbf{\textit{q}} ground state and triple-\textbf{\textit{q}} phase at special conditions, with previously proposed propagations.

Although the macroscopic measurements described here cannot provide direct evidence for a skyrmion lattice (SkL), the magnetoelastic response --- particularly the volume effect --- nevertheless offers clear indications that the SkL phase strongly couples to the underlying lattice. Despite the volume effect being compound specific, the distinction of an intermediate phase with a low expansion effect appears to be a common characteristic for skyrmion compounds. Our approach may also be applicable more generally to other frustrated antiferromagnets with complex spin textures.

Microscopic or resonance methods can provide further insight into the stabilization mechanisms of the SkL phase. Further magnetoelastic experiments should reveal generalized features by also considering the properties of other centrosymmetric skyrmion host compounds and desirably a comparison to non-centrosymmetric skyrmion compounds. Ultimately, an investigation of the lattice dynamics (hysteresis, relaxation) is recommended if dynamic effects of skyrmions are the subject of investigation.

\section*{Data availability}

Data is available upon reasonable request from the contact authors; data underpinning this work are also available from 
\url{https://datashare.tu-dresden.de/s/45gMjMaasjHQAai}
.

\newpage

\appendix
\section*{Appendix A: Completing the magnetostrictive matrix}
\addcontentsline{toc}{section}{Appendix A. Completing the magnetostrictive matrix}

\renewcommand{\thefigure}{A\arabic{figure}}
\setcounter{figure}{0}

\begin{figure*}[htb!]
  \includegraphics[width=\linewidth]{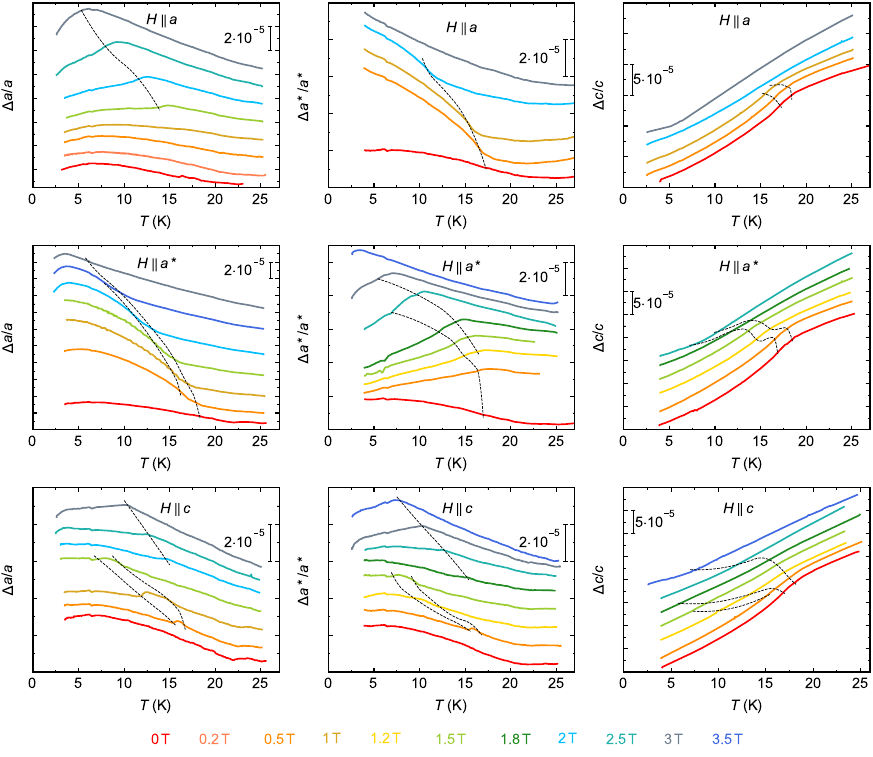}
  \caption{Fully experimentally accessed dilatometry tensor by thermal expansion (TE). The measurements were conducted at several fixed magnetic fields, colour-coded at the bottom of the figure. All measurements were taken after zero field cooling (ZFC) and the transitions are indicated by dashed lines. All the curves follow a sequence from bottom to top (0\,T to 3.5\,T, see also Fig.~2) and are shifted for better visibility.}
  \label{fig:thermalexpansion}  
\end{figure*}

\begin{figure*}[htb]
  \includegraphics[width=\textwidth]{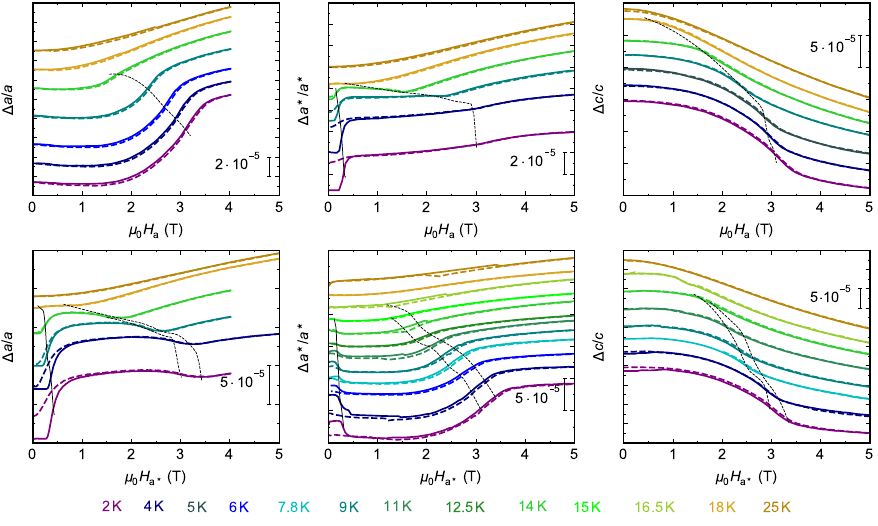}
  \caption{Magnetostriction (MS) with magnetic fields applied along the $a$ (upper row) or $a^*$-direction (lower row), arranged following eq.~\ref{matrix}. For completeness, MS curves with field in $c$-direction are shown in the main text (Fig.~\ref{fig:ms_c}) and would lead to an arrangement like in Fig.~\ref{fig:thermalexpansion} if they were inserted as the lowest row. The measurements were conducted at several fixed temperatures (see colour-code), after zero field cooling (ZFC). All the curves follow a sequence from bottom (2\,K) to top (25\,K) and are shifted for better visibility. Phase transitions are indicated by dashed lines.}
  \label{fig:magnetostriction}  
\end{figure*}

Together with the MS-results in $c$-oriented fields (comp. Fig.~\ref{fig:ms_c}), we can present the full dilatometric matrix according to eq.~\ref{matrix} as an array for both, TE ($\varepsilon_{j}^i(T)$) and MS ($\varepsilon_{j}^i(\textbf{H})$). 

Figure~\ref{fig:thermalexpansion} shows the array of all TE-curves of Gd$_3$Ru$_4$Al$_{12}$, following the definition given by eq.~\ref{matrix}. The MS curves with fields in-plane are shown in Fig.~\ref{fig:magnetostriction} following the same principle.
\subparagraph{}
The temperature dependent TE curves with fields in the \underline{basal plane} reveal only one of the zero field anomalies (see Fig.~\ref{fig:thermalexpansion}) up to high fields for magnetic fields in $a$-direction, whereas in $a^*$-direction both nearly parallel anomalies could be followed throughout the whole field-range. Generally, the courses of the longitudinal directions $\varepsilon_{a}^{a}$ and $\varepsilon_{a*}^{a*}$ start with a similar positive slope, whereas the transversal $\varepsilon_{a}^{a*}$ and $\varepsilon_{a*}^{a}$ are of similar decreasing character. This demonstrates the distorting effect of the field interaction in the basal kagome plane. Above the ordering temperature, the expected general expansion of the paramagnet becomes apparent.
\subparagraph{}
The behaviour with magnetic fields aligned along the \underline{$c$-direction} is of strong interest, since a clear effect of the presumed SkL phase appeared in the MS (see~Fig.~\ref{fig:magnetostriction}). 
The zero field anomalies evolve to lower temperatures at higher fields and separate from each other. Right below the transition at lower temperatures opens a smaller phase, indicated by a third transition, recordable between 0.5~T and 2.0~T, approximately. Extended crystal lengths in-plane are a special feature of the enclosed phase, leading to a positive lattice expansion. So the volume effect can be recorded in TE data too.
\subparagraph{}
Considering the MS experiments, for field treatment in the \underline{basal plane} ($\boldsymbol{H}\parallel a$ and $\boldsymbol{H}\parallel a^*$), a steep jump of the components $\varepsilon_{a}^{a*}$ and $\varepsilon_{a*}^a$ is clearly visible at low temperatures. This is part of an irreversible effect, which occurs in three different measurement-series at small fields up to about 0.3~T (solid lines in Fig.~\ref{fig:magnetostriction}) over the entire range without significant temperature dependence. This hysteretic behaviour denotes the already mentioned domain selection, which is in line with TE results. Following the overall course of the MS curves, the longitudinal expansions $\varepsilon_{a*}^{a*}$ and $\varepsilon_{a}^a$ also show a similar remarkable expansion up to about 3.5~T, while the positive slope is less abrupt for the transverse components $\varepsilon_{a}^{a*}$ and $\varepsilon_{a*}^a$. Note, the curves recorded with field in $c$-direction (Fig.~\ref{fig:ms_c}) follow a behaviour similar to the corresponding longitudinal measurements in-plane. 

Like in TE the anomalies are recorded by analyzing the inflection points. Compared to TE, the anomalies in MS measurements were similar and more distinct. For fields in $a$-direction, we can find one clear transition, whereas in $a^*$-direction, again, two parallel transitions over the full temperature-range could be recorded.


\ack

Strong thanks are expressed for the provision and characterisation of high quality single crystals by the Department of Applied Physics and Quantum-Phase Electronics Center, University of Tokyo. We thank T.~Matsumura for fruitful discussions. This research was supported by the DFG through CRC1143 (Project-id 247310070). This work is supported by the Deutsche Forschungsgemeinschaft (DFG, German Research Foundation) via Transregio TRR 360 -- 492547816 and, partially, by the Japan Science and Technology Agency via JST FOREST (JPMJFR2238) and as part of Adopting Sustainable Partnerships for Innovative Research Ecosystem (ASPIRE), Grant Number JPMJAP2426. It was further supported by JSPS KAKENHI Grant Nos. JP25K17336, JP25K24552, JP26H00644 and JP26H01290.

\bibliographystyle{unsrt.bst}
\bibliography{bibnew010225_new.bib}


\newpage
\title{Supplementary information:\\
Magnetostriction of Gd$_3$Ru$_4$Al$_{12}$: indication of skyrmion phases by lattice effects}

\newcommand\mybar[1][black]{\begingroup\color{#1}\kern1pt\rule[-\dp\strutbox]{1pt}{\baselineskip}\kern1pt\endgroup}
\newcommand{\highlight}[1]{\colorbox{red!10}{$\displaystyle#1$}}
\newcommand{\m}[1]{\overline{#1}}
\newcommand{\M}[1]{\underline{#1}}
\newcommand{\mbf}[1]{\boldsymbol #1}
\newcommand{\V}[1]{ \stackrel{=}{\boldsymbol #1}}
\newcommand{\B}[1]{#1}
\newcommand{\prg}{\sl}
\newcommand{\use}[1]{\vspace{0.5cm} Usage: {\prg{ #1}} \vspace{0.5cm}}
\newcommand{\bra}[1]{\langle #1|}
\newcommand{\ket}[1]{|#1\rangle}
\newcommand{\threej}[2]{\left( \begin{array}{ccc} #1 \\ #2 \end{array} \right)}
\newcommand{\sixj}[2]{\left\{ \begin{array}{ccc} #1 \\ #2 \end{array} \right\}}
\newcommand{\hili}[1]{{#1}}
\newcommand{\hl}[1]{{#1}}
\newcommand{\Bell}{\ensuremath{\boldsymbol\ell}}
\newcommand{\bm}[1]{\boldsymbol #1}
\newcommand{\Trace}[1]{\rm Tr \{ #1 \} }

\vspace{3em}

\renewcommand{\thefigure}{S\arabic{figure}}
\setcounter{figure}{0}
\renewcommand{\theequation}{S\arabic{equation}}
\setcounter{equation}{0}
\renewcommand{\thesection}{S\arabic{section}}
\setcounter{section}{0}
\makeatletter
\renewcommand\@biblabel[1]{[S#1]}
\renewcommand\@cite[2]{[S#1\if@tempswa, #2\fi]}
\makeatother

\section{Exchange striction procedure with isotropic elasticity}
Since we model exchange by the RKKY-approach, our resulting equations contain properties in real space and in reciprocal space. It is necessary to understand the relationship between both spaces in distortion processes to explain the modification of the Fermi surface in our calculation. 

\begin{figure*}[tbh]
  \includegraphics[width=0.7\textwidth]{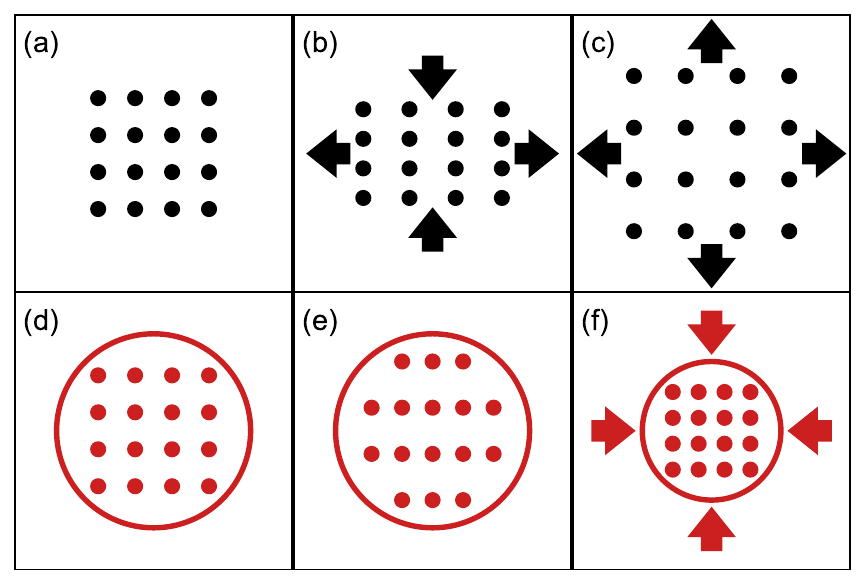}
  \centering
  \label{spherical}
  \caption{Exchange striction procedure in real space (a-c) and reciprocal space (d-f) under the assumption of isotropic elasticity. Panels (a) and (d) denote the initial situation, whereas panels (b) and (e) show the ordinary behavior of an exchange striction process with conserved volume and panels (c) and (f) show a process with expanding volume. The red circle in panels (d-f) symbolizes the Fermi surface.}
\end{figure*}
In Fig.~\ref{spherical} the influence of strain on the Fermi surface is illustrated on a simple example, a quadratic (simple cubic) lattice with a circular (spherical) Fermi surface.  Real space is shown in Fig.~\ref{spherical}~(a-c) and reciprocal space in Fig.~\ref{spherical}~(d-f). Two types of strains are considered, (b,e) an anisotropic strain, conserving the reciprocal volume, and (c,f) a pure volume strain. The anisotropic strain (b) will conserve the density of $k$-points in reciprocal space and therefore the Fermi surface will have the same shape and size in the strained crystal. 
Such anisotropic strain will change the $\boldsymbol{R}_{ij}$ and not the $k_\gamma$, leading to a non-zero $\partial\kappa$ (defined later by eq.~\ref{defkappa}). 
On the other hand, the volume strain (c) will change the density in $k$-space and thus lead to a modification of the size of the Fermi surface as shown in Fig.~\ref{spherical}~(f). Such volume strain changes both, $k_\gamma$ and $\boldsymbol{R}_{ij}$ and results in $\partial\kappa$~=~0.
This conclusions also are valid for any lattice with any shape of the Fermi surface, also hexagonal lattices as discussed for this compound. It allows to predict the derivative of the Fermi surface (as described by $k_x$,~$k_y$,~and~$k_z$) with respect to anisotropic and volume strain in equations~4~and~\ref{defkappa}.

Note that our model can only assume the Fermi surface as an ellipsoid. In general, the Fermi surface is a nontrivial geometrical manifold, so that simple exchange models can never explain the exchange striction completely. 
\subparagraph{}
The purpose of the further supplement is to clarify details of the theoretical considerations in the main text, therefore two separated subjects have to be approached for our calculation by eq.~4 in the main text, which is a result of the model presented in this section. The first one is a model for the exchange, taking into account the positions of the neighboring atoms, especially regarding hexagonal symmetry. Secondly an elastic constants matrix will be calculated in order to calculate back from stresses to strains.

\section{Three-dimensional RKKY model}
The two-ion interaction between Gd$^{3+}$ ions in a metal can contain two contributions:

\begin{equation}
{\mathcal J}_{\alpha\beta}(\mbf R_{ij})=\delta_{\alpha\beta} {\mathcal J}(\mbf R_{ij})^{\rm RKKY}+{\mathcal J}^{\rm CD}_{\alpha\beta}(\mbf R).
\label{Jsum}
\end{equation}
The second term, the classical dipole interaction between Gd spins as an anisotropic exchange, can be noted as

\begin{equation}
{\mathcal J}^{\rm CD}_{\alpha\beta}(\mbf R)=\frac{\mu_0}{4\pi} (2\mu_B)^2 \frac{3R_{\alpha}R_{\beta}-\delta_{\alpha\beta}R^2}{R^5}.
\label{cd}
\end{equation}
The dipolar interaction can be calculated \textit{ab initio} from the crystal structure.

The first term in eq. \ref{Jsum}, the RKKY interaction, is given by generalising the expression
5.7.35 in \cite{jensen91-1} to allow for an anisotropy in the Fermi
surface as described by the Fermi wave vector $\mbf k$~=~($k_x$,~$k_y$,~$k_z$)

\begin{equation}
{\mathcal J}^{\rm RKKY}(\mbf R_{ij}) = A (\sin(2 \kappa)- 2 \kappa \cos(2 \kappa))/(2 \kappa)^4
\label{rkkz3d}
\end{equation}
with

\begin{eqnarray}
\kappa^2&\equiv&k_x^2R_x^2 + k_y^2 R_y^2 + k_z^2 R_z^2. 
\label{defkappa}
\end{eqnarray}
This RKKY-like model was used to calculate $\partial {\mathcal J}^{\rm RKKY}(\mbf R_{ij})/\partial \varepsilon_\alpha$ in eq.~4. We have to consider the strain dependence of the distance vector $\mbf R_{ij}$ and of the Fermi surface described by $k_x$, $k_y$, and $k_z$ in \ref{defkappa}. The result is 

\begin{equation}
\frac{\partial{\mathcal J}^{\rm RKKY}(\mbf R_{ij})}{\partial \varepsilon_\alpha} = \frac{\partial {\mathcal J}^{\rm RKKY}(\mbf R_{ij})}{\partial \kappa}\left(\sum_{\gamma=1,...,3}\left.\frac{\partial\kappa}{\partial k_\gamma}\frac{\partial k_\gamma}{\partial \varepsilon_\alpha}\right|_{\boldsymbol R_{ij}=0} + \sum_{\gamma,\gamma'=1,...,3}\frac{k_\gamma^2R_{ij}^\gamma R_{ij}^{\gamma'}}{\kappa}\frac{\partial\varepsilon_{\gamma\gamma'}}{\partial\varepsilon_\alpha}\right)
\label{chainrule}
\end{equation}

\begin{figure*}[tbh]
  \includegraphics[width=0.7\textwidth]{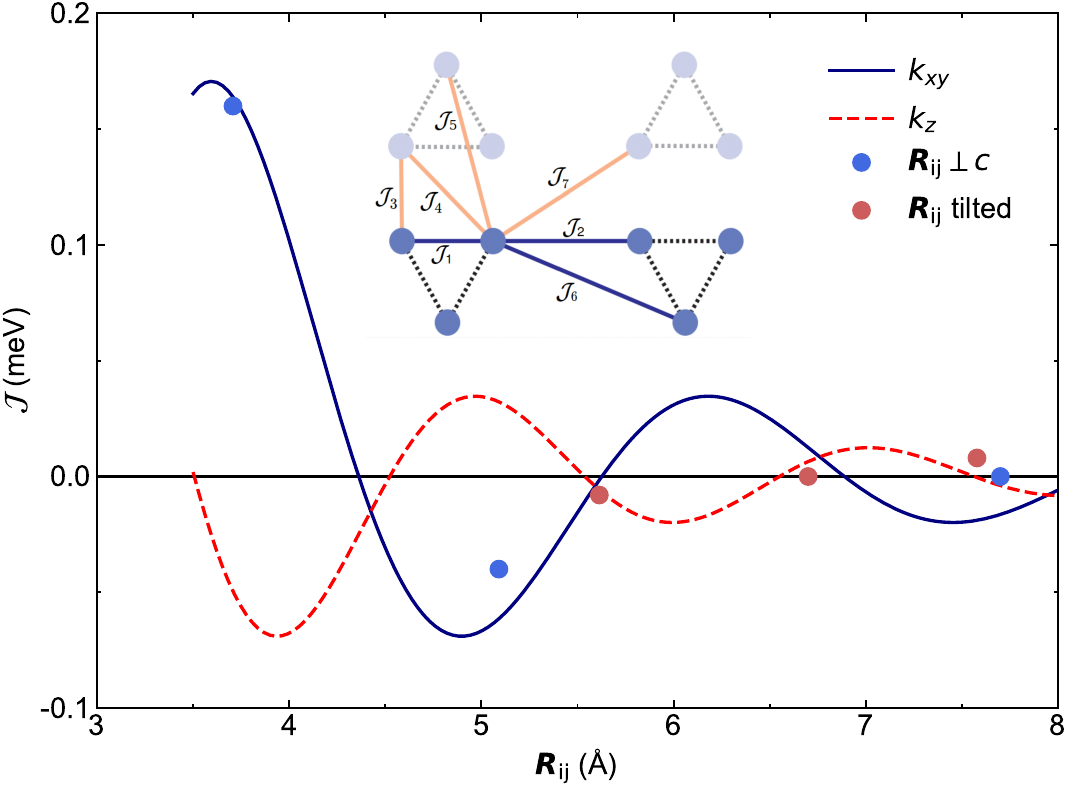}
  \centering
  \label{modelrkky}
  \caption{RKKY interaction in-plane (blue) and out-of-plane (red) is indicated by lines. The points in similar colors indicate results of a former model [S2]. The position of the considered neighbour is indicated in the inset on the top.}
\end{figure*}

To calculate the exchange, an additional model is required that assigns suitable values for the parameters $A$, $k_{xy}~\equiv~k_x~=~k_y$ and $k_z$. The restricions for the Fermi wave vectors originate from hexagonal crystal symmetry. Our measurements do not deliver any quantitative information for this directly, but the supplement of \cite{hirschberger_2019} provides exchange values for the first seven neighbors in units of $\mathcal J_1$. On this basis, we were able to design our RKKY model. For this purpose we use $\mathcal J_1$ = 0.16~meV and found appropriate RKKY parameters given in the main text. Figure \ref{modelrkky} images our modeling by decoupling eq. \ref{rkkz3d} to an in-plane contribution modulated by $k_{xy}$ and an $c$-axis contribution modulated by $k_z$. The blue points denote neighbouring in-plane positions, whereas red points are neighbours with in-plane and $c$-axis contributions (tilted connection vector). 

We performed simulations up to the sixth neighbour and also with fewer. When only the first neighbour is taken into account, only the hexagonal $c$ axis anisotropy is present, but the overall effect has the wrong sign. This was corrected by taking the second-nearest neighbour into account, as the derivative of the exchange at this position has a different sign and is larger. However, no phase transitions before saturation appear in both cases. Taking the third-nearest neighbour into account, the transitions could be simulated. In fact, including this interaction allowed each phase to be found with the correct propagations, in particular the single-\textit{\textbf{q}} ground state and the triple-\textit{\textbf{q}}, which underlines the special role of the third nearest neighbour in the exchange pattern within the present model. This is interesting because this neighbour is the first one out-of-plane. We can conclude that contributions out-of-plane are a prerequisite for the formation of the commensurate triple-$\textit{\textbf{q}}$ magnet in our exchange-model. This was also the result of another model suitable for explaining x-ray effects in the same compound \cite{mo2025}. 

For completeness, we also performed a calculation using a uniform $k_\mathrm F$ in all directions. With this approach we could never simulate magnetic transitions for this compound. Differed calculations emphasize that the sign of the derivative at the position of the first neighbour out-of-plane has to be negative. In our model this is only realistically achievable with a prolate Fermi surface, which is reasonable in this crystal symmetry. Consider in this regard the red point at about $\mbf{R}_{ij}$~=~5.6\,$\text{\AA}$ in Fig. \ref{modelrkky}, denoting exchange and position of this neighbour. Modeling with the blue in-plane curve would lead to a positive derivatve, with which the observed physics could not be modeled. It is impossible to shift the curve to fulfill this condition, with maintained desired modeling for the first two neighbours. Therefore we introduce an ellipsoidic Fermi surface. The third neighbour is nearly completely located in $c$ direction. Indeed, our best modeling for $k_z$ shifted the curve on top of the considered red point with a strong negative slope on this position.

\section{Empirical modeling of the elastic-constants tensor}
Our simulation calculates the stress and derives the strain tensor in Voigt notation from it by $c^{\alpha\beta}\varepsilon_\beta = \sigma^{\alpha}$, equivalent to eq.~4 in the main text. Following the crystal symmetry, the general elastic constants matrix for hexagonal systems is given as
\begin{equation}
c^{\alpha\beta} = 
\left(\begin{array}{cccccc}
c^{11} & c^{12} & c^{13} &  & &\\
c^{12} & c^{11} & c^{13} & & 0 &\\
c^{13} & c^{13} & c^{33} & & &\\
& & & c^{44} & &\\
& 0 & & & c^{44} &\\
& & & & & \frac{c^{11} - c^{12}}{2}\\
\end{array}\right).
\label{assumption}
\end{equation}
For this purpose we take into account the length dependent elastic relationship between all atoms. Intuitively, this can be understood as a spring model. All the contributions have to be considered in the coordinate system of the elastic constants matrix, so we write the relation as:
\begin{equation}
c^{\alpha\beta\gamma\delta} = \sum_{ij=1...3}{Be^{-\left({|\boldsymbol{R}_{ij}|}/{D}\right)^2}} \frac{R_{ij}^\alpha R_{ij}^\beta R_{ij}^\gamma R_{ij}^\delta}{|\boldsymbol{R}_{ij}|^2}.
\label{mamod}
\end{equation}
In this empirical formula two constants are included. $D$ = 3\,\AA{} describes a typical length scale, whereas $B$~=~25\,meV/\AA{}$^2$ leads to a typical elastic energy scale in general for all compounds. Taking into account atoms in distances up to 16\,\AA{}, eq.~\ref{mamod} leads to the following elastic constants:
\begin{equation}
\begin{array}{c}
c^{11} = 185.0~\mathrm{GPa},~~c^{33} = 182.0~\mathrm{GPa}, \\c^{13} = 60.8~\mathrm{GPa},~~c^{12} = 61.8~\mathrm{GPa},\\ c^{44} = 60.2~\mathrm{GPa},~~c^{66} = 61.6~\mathrm{GPa}. 
\end{array}
\end{equation}
This tensor exactly resembles the hexagonal assumption (see eq.~\ref{assumption}), but shows only weak $c$ axis elastic anisotropy. With these values the general trend of the expansion curves could be modeled satisfactorily.
\subparagraph{}
Finally we want to report on noteworthy consequences of our cohesive magnetoelastic modeling. 
Inserting eq.~\ref{chainrule} in eq.~4 and taking the sum of $\alpha$=1,2,3 leads to 

\begin{equation}\label{eight}
\sigma_1 + \sigma_2 + \sigma_3 = 0.
\end{equation}
That indicates the isotropic magnetostrictive stress by RKKY driven exchange striction is zero in our model. Our calculation resembles a case described by the panels Fig.~\ref{spherical} in our exchange striction model.

With an elastic-constants tensor of the form of eq.~\ref{assumption} this would mean that no volume effects could be described when the elastic constants are isotropic, whereas ansiotropic elastic constants induce volume effects. This is in line with experimental volume considerations on a large series of measurements on Gd$^{3+}$ compounds~\cite{lindbaum02-1}. Here, the authors found always only small volume effects for cubic compounds (no anisotropy of elastic constants) and different magnitudes of volume effect in other cases. From these experiments it is clear that our magnetoelastic modeling resembles the major effects and is close to a realistic scenario.

However, the results of our calculation conserve volume in the entire field range. Our experiments, instead, show a general behaviour dominated by the expansion in $c$-axis. Note that Poisson ratios do not apply in situations with multiaxial stress. Despite, we find in this and other compounds a volume-effect dominated by the anisotropic direction. Conceivably eq.~\ref{eight} is non-zero so that a Poisson-like effect is supported regarding the strains.
Another base of further discussions is to include off-diagonal elastic constants that account for shear stresses. Next to changed elastic constants this is also a possibility to explain the magnetoelastic effect of the SkL, as in GdRu$_2$Si$_2$ \cite{sourd_2026}. In this regard our calculated shear stresses $\sigma_{4...6}$, should be capable of the missing volume effects. Indeed, we find that the in-plane shear force $\sigma_{6}$ has a notable effect, whereas the result of the calculation of the other both stress components is practically zero. The advertised more detailed methods are beyond the scope of the current simulation and is a challenge for modeling in the future.\\


\end{document}